\documentclass[superscriptaddress,reprint,
 amsmath,amssymb,
 aps,
 ]{revtex4-2}

\usepackage{graphicx}
\usepackage{dcolumn}
\usepackage{bm}
\usepackage{hyperref}
\usepackage{xcolor}

\begin{document}
\preprint{APS/123-QED}
\title{Autocorrelation time of the disordered Kuramoto model depends nonmonotonically on the strength of disorder}

\author{Demetrio Di Donfrancesco}
\affiliation{%
Department of Physics, Humboldt Universität zu Berlin, Newtonstr 15, 12489 Berlin, Germany 
}%
\affiliation{%
Politecnico di Torino, Corso Duca degli Abruzzi 24, Torino, 10129,  Italy }%
\author{Ralf Toenjes}
\affiliation{%
Department of Physics, Humboldt Universität zu Berlin, Newtonstr 15, 12489 Berlin, Germany 
}%
\author{Benjamin Lindner}
\affiliation{%
Department of Physics, Humboldt Universität zu Berlin, Newtonstr 15, 12489 Berlin, Germany 
}%

\date{\today}

\begin{abstract}
Networks of oscillators with disordered coupling display a rich phenomenology, even in their asynchronous states.
Through numerical simulations of the disordered Kuramoto model in the asynchronous regime, we uncover a previously unreported maximum in the correlation time for intermediate values of coupling disorder strength $k$.
To obtain an analytical confirmation of this non-monotonic behavior, we employ two different analytical approaches in the limits of weak and strong coupling disorder. 
According to the Pr\"user-Engel theory for the correlation function at weak disorder, the correlation time initially grows quadratically in $k$, whereas for strong disorder rescaling arguments suggest that the correlation time drops with $1/k$.  These analytical results agree with the numerical simulations in the considered limit cases. Although a unified description covering the intermediate regime is still lacking, we provide a qualitative argument relating the maximum in the correlation time to the asymmetric broadening of the single-oscillator spectra upon increasing the strength $k$ of the disorder.
\end{abstract}

\maketitle
\section{Introduction}
Models of coupled oscillators can describe many phenomena in physics, biology, and other fields of science.  Most often they have been used to study synchronization seen, e.g., in nonlinearly coupled pendula, in populations of fireflies, or in nerve cells in the brain  \cite{PikRos01}. In many of  these systems, as for instance, in the paradigmatic Kuramoto model of sinusoidally coupled  phase oscillators \cite{Kuramoto_1984,AceBon05,Strogatz_2012}, there is a competition between the disordering effect of oscillator heterogeneity (the oscillators have different natural frequencies) and the ordering effect of the coupling. Changing a control parameter one of these opposing effects may prevail and a transition between incoherence and the appearance of global order, i.e. synchronization, may be observed.

Particularly in the case of neural networks, however, the opposite extreme of a completely asynchronous state is also often encountered in experiments \cite{PouPet08,HarThi11} which is relevant for the computations performed on incoming stimuli \cite{RenDel10} and therefore of interest for theoretical explorations \cite{AbbVan93,VanSom96,Bru00,LerUrs06,Ost14,DumWie14}. The asynchronous activity is statistically rich, e.g., it possesses nontrivial temporal correlations, and is determined by the details of the coupling and the single-oscillator dynamics. Even if the single oscillator's dynamics is completely deterministic, a random connectivity leads to an effective stochastic dynamics (random coupling to the other oscillators in the network acts as an effective input noise), that  can be aptly captured in the framework of a dynamical mean-field theory \cite{DeD78}. Moreover, for particularly simple setups like nonlinearly coupled rate units \cite{SomCri88,AljSte15,KadSom15,MasOst17} and rotator networks \cite{VanLin18,RanLin22,RanLin23},  differential equations for the self-consistent correlation function of the colored network noise can be obtained. For more involved networks of randomly coupled integrate-and-fire neurons, mean-field arguments lead to self-consistent single-neuron simulation schemes that permit to determine the correlation function \cite{LerSte06,DumWie14,WieBer15,PenVel18} or to a multidimensional Fokker-Planck equation that includes correlated noise via a Markovian embedding \cite{VelLin19,VelLin21}. 

A particularly intriguing case is that of the Kuramoto model with disorder, both in the frequencies and in the coupling coefficients, studied already in detail in the 1990's by Daido \cite{Daido_1992} and Stiller and Radons \cite{Stiller_Radons_1998} but has attracted renewed attention more recently \cite{KloLiz14,OttStr18,PazGal23,PruRos24,Prüser_Engel_2024,Kati_Ranft_Lindner_2024,LeoPaz25}.  Stiller and Radons in their early work developed an effective stochastic single-oscillator description with a self-consistent colored noise. This description has been used as a starting point by Pr\"user and Engel \cite{PruRos24, Prüser_Engel_2024} to find the self-consistent correlation statistics for weak coupling by a perturbation expansion, whereas it was used by Kati et al. \cite{Kati_Ranft_Lindner_2024} to employ an iterative mean-field scheme for the single-oscillator simulations of the stationary fluctuations with self-consistent statistics (see also the extension to the case with inertia by Kati et al. \cite{Kati_Toenjes_Lindner_2025}).

The present work builds on these previous results and explores specifically the extent of the temporal correlations 
that emerge in the network due to the disordered coupling. Put differently, how coherent are the network fluctuations, in the absence of synchronization, and how do the characteristics of the temporal coherence, the correlation time, depend on the strength of the disorder? 
We will show that this relation is nontrivial, in the sense that the fluctuations in the network noise become most coherent (the correlation time is maximized) for an intermediate strength of the coupling disorder. 

To better understand this numerical observation, we use the results of Pr\"user and Engel’s perturbation approach \cite{Prüser_Engel_2024} to find an approximate expression for the correlation time in the weak disorder regime. The system's behavior in the strong disorder regime is obtained through a scaling argument applied to the governing equations. Combining the two results makes it plausible that at least one maximum of the correlation time should exist.

This paper is organized in four parts. In Sec. II, the model is introduced, including details about the simulations, and the statistical observables of interest are presented. We then lay out two different approaches to characterize the correlation time, for weak and for strong coupling disorder, respectively in Secs. III and IV. We close by summarizing our results and briefly discussing possible extensions and open problems. 
\section{The model}
We consider a fully connected network of \(N\) oscillators, whose dynamics is described by the disordered Kuramoto model.  The equations governing the evolution of each oscillator phase in time are
\begin{equation}
\dot{\theta_\ell}(t)= \omega_\ell +\sum_{m=1}^N{\mathrm{K}_{\ell m}\sin(\theta_m(t)-\theta_\ell(t))}, \quad l=1,\ldots,N. \label{Kuramoto}
\end{equation}
The natural frequencies \(\omega_\ell\) are assumed to be Gaussian distributed with variance $\sigma_\omega^2$ and vanishing mean
\begin{equation}
    \omega_\ell = \sigma_\omega G_\ell,\qquad G_\ell \sim \mathcal{N}(0,1).
\end{equation}
Each oscillator \(\ell\) is coupled to every other oscillator \(m\) according to the connectivity matrix \( \mathrm{K}_{\ell m}\) that we also assume to be Gaussian with a small non-vanishing mean
\begin{equation}
\quad \mathrm{K}_{\ell m} = \frac{K}{N}+\frac{kG_{\ell m}}{\sqrt{N}},
\qquad G_{\ell m} \sim \mathcal{N}(0,1).
\end{equation}
In addition to a mean-field coupling component \(K/N\), the interaction matrix contains a disordered contribution with Gaussian entries and a magnitude controlled by the parameter \(k\). We will call $\sigma_\omega$ the frequency disorder and $k$ the coupling disorder strength. In the incoherent state, below the synchronization threshold \cite{Kati_Ranft_Lindner_2024}, and in the large network limit $N\to\infty$ the sum of the mean-field contributions to the oscillator dynamics becomes negligible compared to the sum of the random contributions, which remains finite. Therefore, we focus in this work on the model with \(K=0\)
\begin{equation}
\dot{\theta}_\ell(t) = \sigma_\omega G_\ell+\frac{k}{\sqrt{N}}\sum_{m=1}^N{G_{\ell m}\sin(\theta_m-\theta_\ell)}  \label{Kur2}.
\end{equation}
We note that we primarily focus here on completely independent coupling, also for the coupling coefficients of two oscillators $\mathrm{K}_{ij}$ and $\mathrm{K}_{ji}$; if these coefficients are taken to be correlated, a so-called Volcano transition can be obtained \cite{Daido_1992,Stiller_Radons_1998}, which has been analytically explored more recently by different authors \cite{OttStr18,Prüser_Engel_2024,LeoPaz25}.

\begin{figure}[h]
\includegraphics[width=\columnwidth]{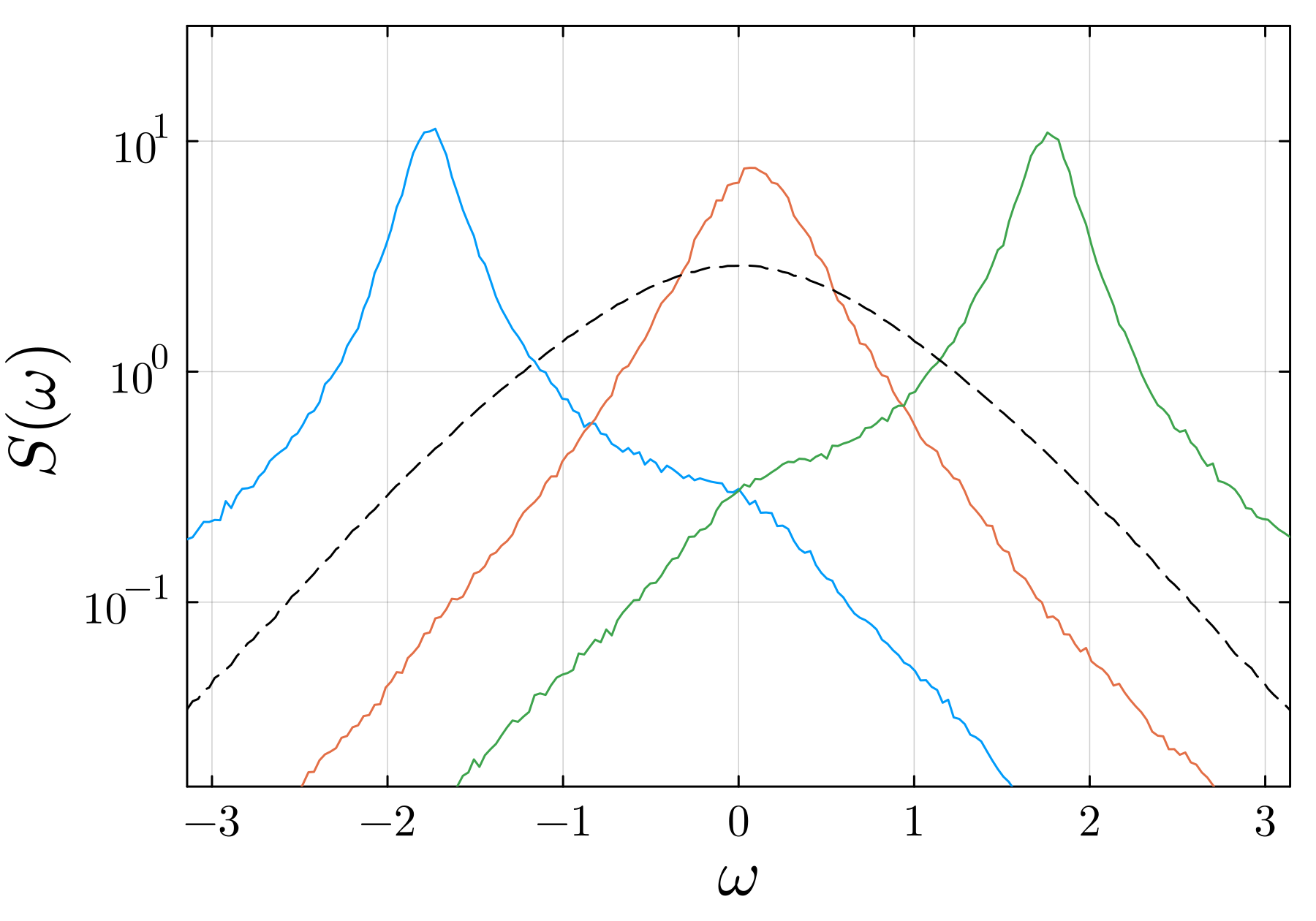}
\caption{\label{fig:single oscillator} Single oscillator power spectra \(S_{z_l}\) (solid lines) and average power spectrum \(S_z\) (dashed line) with \(k=1, \sigma_\omega=1\). The three colored spectra portrayed belong to oscillators with natural frequencies of \(\omega=-2.0\) (blue), \(\omega=0.1\) (orange), \(\omega=2.0\) (green). } 
\end{figure}

Applying a common simplification, the sine coupling of the interaction term is expressed as a product of complex exponentials, so that the contributions of all coupled oscillators can be gathered into a single complex-valued local mean field, the local network noise, which acts multiplicatively in the dynamics of \(\theta_\ell\) (see, e.g.,  \cite{Kati_Ranft_Lindner_2024})
\begin{align}
\dot{\theta}_\ell(t)  &=\sigma_\omega G_\ell+\frac{k}  {\sqrt{N}}\sum_{m=1}^N{G_{\ell m}\mathfrak{Im}[e^{i(\theta_m-\theta_\ell)}]} \nonumber &&\\
&=\sigma_\omega G_\ell+\mathfrak{Im}[e^{-i\theta_\ell}\,\zeta_\ell(t)], \label{kur2}
\end{align}
where we have defined the local network noise \(\zeta_\ell(t)\) as 
\begin{equation}
\zeta_\ell(t) =\frac{k}{\sqrt{N}} \sum_{m=1}^N {G_{\ell m}e^{i\theta_m(t)}} . \label{nndef}
\end{equation}
This quantity, for a large network in the asynchronous state, is a Gaussian noise which contains the effective interaction that the system exerts on each oscillator.
As it can readily be seen, solving Eqs.\eqref{kur2} and \eqref{nndef} for the statistics of the oscillator phases and of the network noise poses a self-consistency problem. The network noise is forcing the phases which in turn contribute to the network noise with random weights. As a measure of fluctuations, we analyze the power spectra of the single oscillators, represented through the complex pointers \(z_\ell(t)=e^{i\theta_\ell(t)}\)
\begin{equation}
S_{z_\ell}(\omega):=\lim_{T\to\infty} \frac{\langle \tilde{z_\ell}(\omega) \tilde{z_\ell}^*(\omega)\rangle}{T}, \quad \tilde{z_\ell}(\omega) =\int_0^T e^{-i\omega t}z_\ell(t)dt.
\end{equation}
As we can see in Fig. \ref{fig:single oscillator}, the coupling causes broadening of the single oscillator spectra around the natural frequencies due to phase diffusion. 

\begin{figure}[h]
\includegraphics[width=\columnwidth]{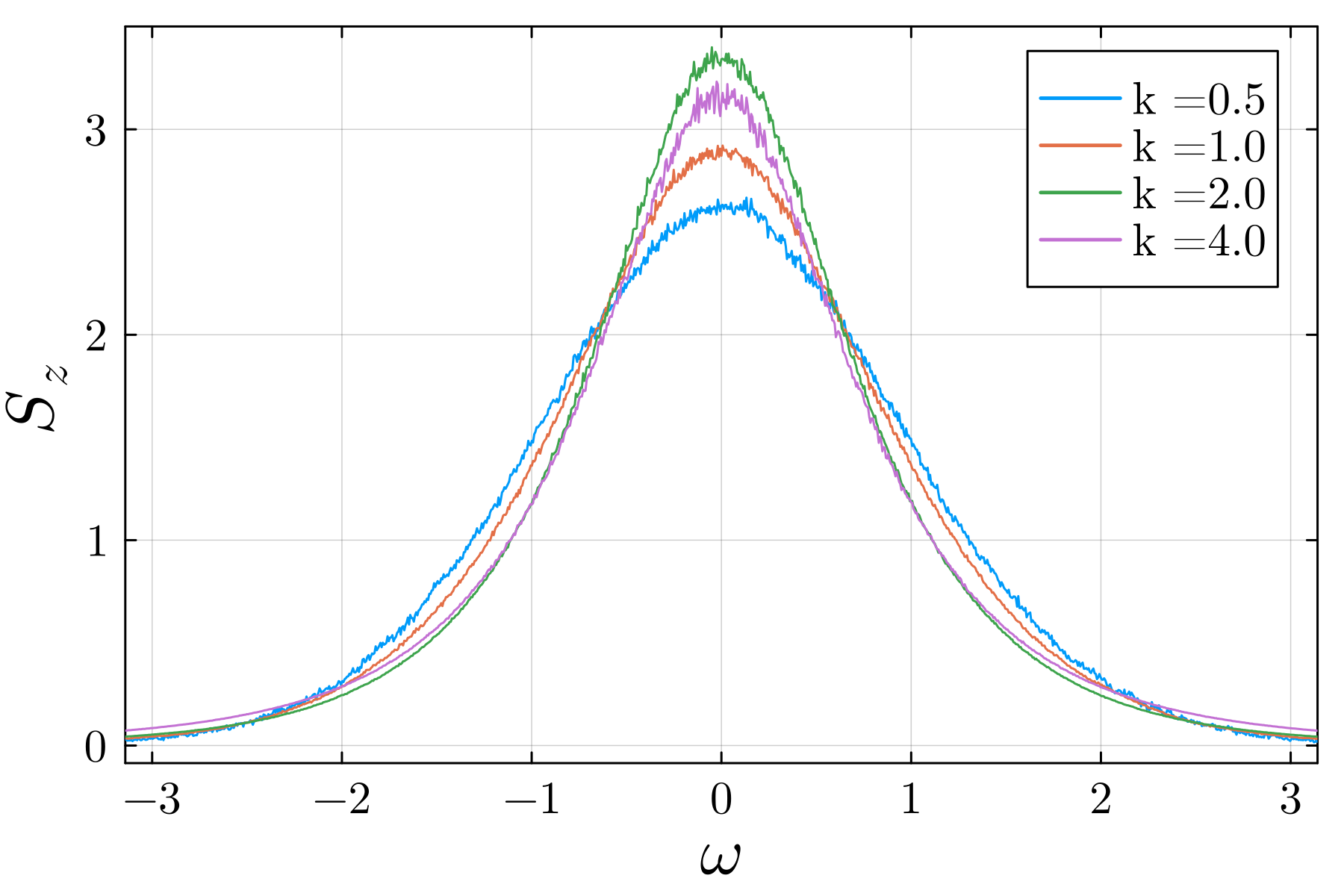}
\caption{\label{fig: NNspectra} Average of the single oscillator power spectra for different values of coupling disorder strength \(k\) and \(\sigma_\omega=1\).}
\end{figure}

We also consider the average of the single oscillator spectra
\begin{equation}
S_z (\omega)= \frac{1}{N}\sum_{\ell=1}^{N}S_{z_\ell}(\omega),
\end{equation}
shown in Fig. \ref{fig:single oscillator} as a dashed line and apparently much broader than the single-oscillator spectra. Fig. \ref{fig: NNspectra} depicts the averaged spectrum \(S_z\) for different values of \(k\), a dependence that will become important below.

Since we are interested in the network noise, we also consider its power spectrum 
\begin{equation}
S_{\zeta}(\omega) = \lim_{T\to\infty} \frac{\langle \tilde{\zeta}(\omega) \tilde{\zeta^*}(\omega)\rangle}{T}.  \label{nnps}
\end{equation}
The index \(\ell\) has been dropped since the local network noises are independent and statistically identical for each oscillator, i.e. \(S_{\zeta_\ell}(\omega)=S_\zeta(\omega)\). This self-averaging property holds specifically because we limit ourselves to the asynchronous state of the system.

\begin{figure}[h]
\includegraphics[width=\columnwidth]{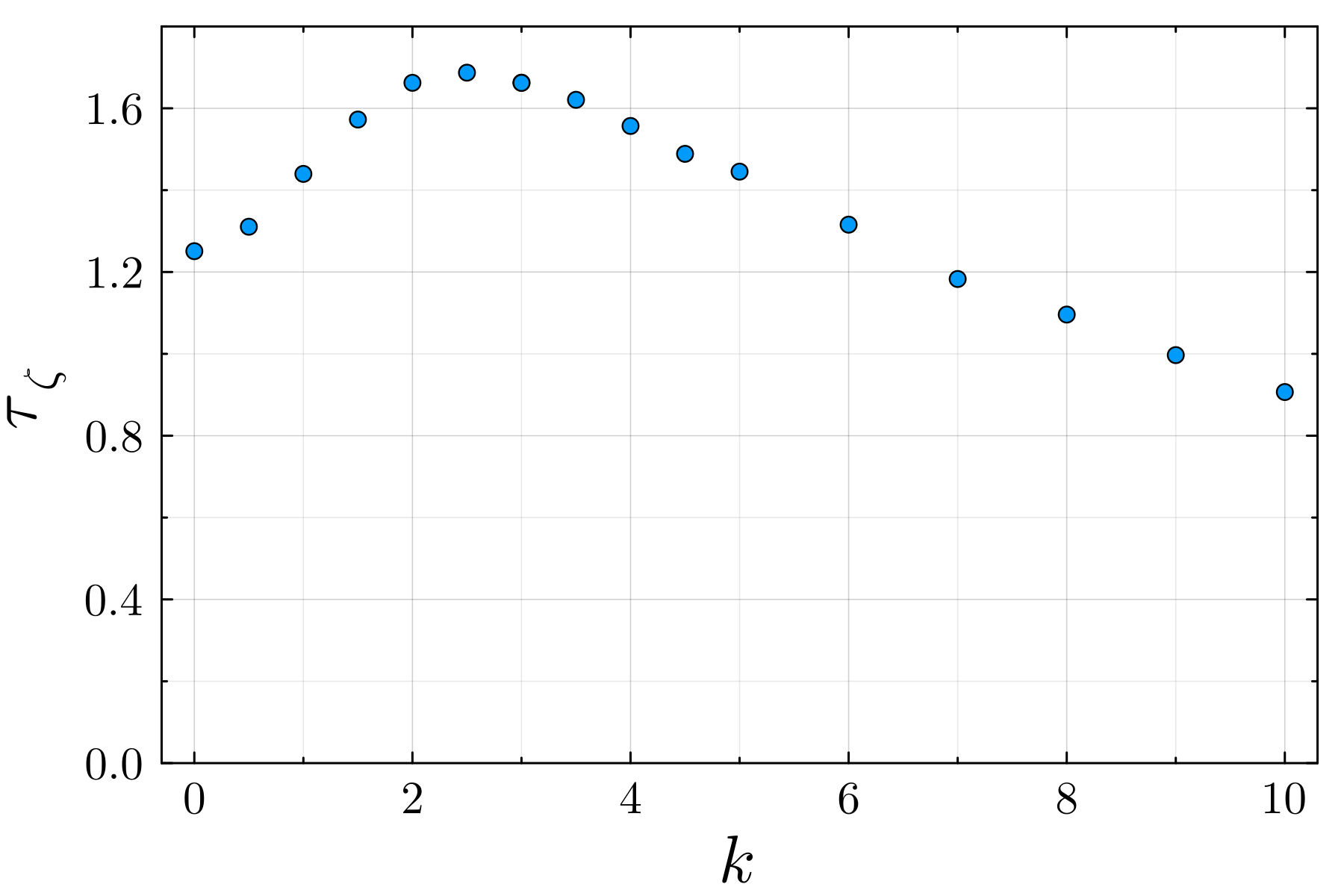}
\caption{\label{fig:Corr_times} Correlation times of the network noise for different values of coupling disorder strength \(k\) obtained by numerical simulations.}
\end{figure}

From the definition \eqref{nndef}, one can show that the network noise power spectrum and the averaged single-oscillator spectrum differ only by a factor \(k^2\) \cite{Kati_Ranft_Lindner_2024}
\begin{equation}
    S_\zeta(\omega)=k^2S_z(\omega) \label{avgps}.
\end{equation}
From the power spectrum the correlation time can be obtained through the Wiener-Khinchin theorem \cite{Gardiner_1985} 
\begin{equation}
    S_\zeta(\omega)=\int_{-\infty}^{+\infty} d\tau\,e^{-i \omega \tau}C_\zeta(\tau).    
\end{equation}
The autocorrelation function of the complex-valued process \(\zeta(t)\) is defined as follows
\begin{equation}
C_\zeta(\tau):= \lim_{t\to\infty} [\langle \zeta(t+\tau) \zeta^*(t)\rangle  - |\langle \zeta(t) \rangle|^2].
\end{equation}
For \(\tau=0\) the variance is obtained as
\begin{equation}
C_\zeta(0)=[\langle |\zeta(t)|^2\rangle  - |\langle \zeta(t) \rangle|^2 = \langle |\Delta\zeta|^2\rangle.
\end{equation}
For independent, identically uniformly distributed phases the mean of the network noise is zero and its variance is $k^2$. The characteristic time scale of the autocorrelation function's decay is the correlation time \(\tau_{\zeta}\), defined as
\begin{equation}
\tau_{\zeta} := \frac{1}{C_\zeta(0)}\int_0^{\infty} d\tau \,\mathfrak{Re}[C_\zeta(\tau)].
\end{equation}
The correlation time \(\tau_{\zeta}\) of the network noise can thus be directly inferred:
\begin{equation}
    \tau_{\zeta} = \frac{S_\zeta(0)}{2\langle|\Delta \zeta|^2\rangle} = \frac{S_\zeta(0)}{2k^2}=\frac{S_z(0)}{2}. \label{eq:tau_S_0}
\end{equation}
As shown in Fig. \ref{fig:Corr_times}, upon varying the strength  \(k\) of the cooupling disorder, the value of \(\tau_\zeta\), measured from the network noise power spectrum at zero, increases until it notably reaches a maximum before steadily decreasing again.

The goal of this paper is to explore this maximum, i.e., to study the behavior of the correlation time in the different regimes of coupling disorder strengths.

The power spectra and consequently the correlation times for different values of $k$ and $\sigma_\omega$ were obtained numerically integrating the governing equations with the Euler method. Two types of statistical averaging were used. For the single-oscillator spectra, we averaged over $n$ independent realizations of the connectivity matrix, keeping the natural frequencies fixed. For the network noise, we instead averaged over both the connectivity matrix and the natural frequencies, resampling both at each run. In both cases, the initial phases $\theta^0_\ell=\theta_\ell(t=0)$ were drawn from a uniform distribution between \(0\) and \(2\pi\) in the first run and set to their final value from the previous run thereafter. Fixed parameters of the simulations were \(N=1000\) oscillators, $n=100$ runs, time step \(\Delta t = 0.01\), and time window $T=200$.
\section{Theory for weak coupling disorder}

In this section we follow the perturbative approach by Prüser and Engel \cite{Prüser_Engel_2024} to calculate the auto-correlation time for small network disorder (\(k\ll \sigma_\omega\)) to the second order in $k$.

As discussed in the previous section regarding Eq. \eqref{nnps} and Eq. \eqref{avgps}, the network noise is statistically identical in each oscillator. For this reason, the model can be reduced to an effective single-oscillator equation
\begin{equation}
 \dot\theta = \omega +\mathfrak{Im} [e^{-i\theta(t)}\zeta(t)].
\end{equation}
Also this single-oscillator problem is characterized by self-consistent noise statistics; a self-consistent numerical treatment of this problem can be achieved through the iterative mean field method (IMF) \cite{Kati_Ranft_Lindner_2024}.
As stated in the introduction, we look here for an approximate analytical description of the system implementing a perturbative expansion in \(k\).

Following Prüser and Engel’s formulation, we introduce a normalized version of the network noise, \(\xi(t)\)
\begin{equation}
    \xi(t) :=\frac{\zeta(t)}{k}.
\end{equation}
Self consistency requires that the autocorrelation function of this noise is the same as that of the oscillator
\begin{equation}
    C_\xi(\tau)= \langle \xi(t+\tau)\xi^*(t)\rangle =\langle \cos(\theta(t+\tau)-\theta(t))\rangle,
\end{equation}
where the average is taken over time and natural frequency distribution. Expanding this expression perturbatively up to second order in \(k\) yields
\begin{equation}
    C_\xi(\tau;k) = C_\xi^{(0)}(\tau)+kC_\xi^{(1)}(\tau)+k^2C_\xi^{(2)}(\tau) + O(k^3) \label{C_xi}.
\end{equation}
The zero-order term \(C_\xi^{(0)}\) 
is the autocorrelation function of the noise in the uncoupled system
\begin{equation}
    C_\xi^{(0)}(\tau) =e^{-\frac{\tau^2\sigma_\omega^2}{2}}. \label{c0}
\end{equation}
Even in this case, the superposition of oscillators with different normally distributed frequencies results in a non-zero correlation time entirely determined by the width of the frequency distribution.

\begin{figure}[h]
\includegraphics[width=\columnwidth]{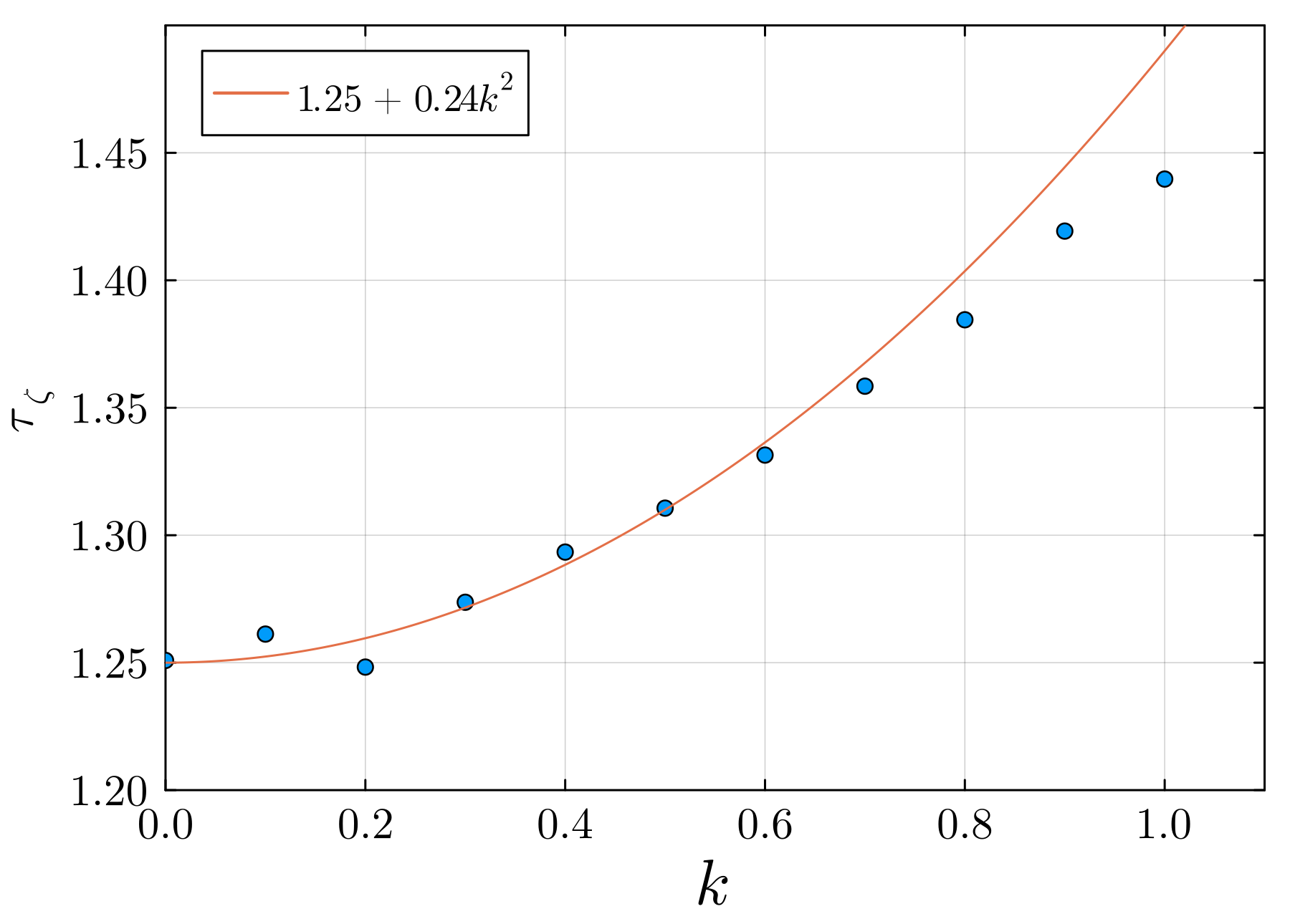}
\caption{\label{fig:smallk} Comparison between the perturbative estimate of the correlation time of the network noise and the values obtained from numerical simulations in the low-\(k\) regime.}
\end{figure}

The first-order term \(C_\xi^{(1)}\) vanishes, while the second-order term \(C_\xi^{(2)}\) is
\begin{align}
C_\xi^{(2)}(\tau)&=\frac{\sqrt{\pi} \, \tau e^{-\frac{\sigma^2_\omega\tau^{2}}{4}} \left(5 \operatorname{erf}\left(\frac{\sigma_\omega\tau}{2}\right) - 3 \operatorname{erf}\left(\frac{3\sigma_\omega\tau}{2}\right)\right)}{16\sigma_\omega} \nonumber &&\\  \label{c2}
&\quad+ \frac{\left(1 - \mathrm{e}^{-2\sigma^2_\omega\tau^{2}}\right) \mathrm{e}^{-\frac{\sigma^2_\omega\tau^{2}}{2}}}{8\sigma^2_\omega},
\end{align}
a formula which for \(\sigma_\omega = 1\) has been derived by Prüser and Engel (cf. Eq. 28 in \cite{Prüser_Engel_2024});
the third order term \(C_\xi^{(3)}\) is again zero.
Putting together expressions \eqref{c0} and \eqref{c2}, and considering that \(C_\zeta(\tau)=k^2C_\xi(\tau)\),  we obtain the following perturbative estimate for the correlation time of \(\zeta (t)\)
\begin{flalign}
\tau_{\zeta}(k) &= \int_0^{\infty} d\tau \frac{C_\zeta(\tau)}{C_\zeta(0)} \approx \int_0^{\infty} d\tau \left(C_\xi^{(0)}(\tau)+k^2C_\xi^{(2)}(\tau) \right)\nonumber   &&\\
& \approx \sqrt{\frac{\pi}{2\sigma_\omega^2}}+\frac{\sqrt{2\pi}(3-\sqrt{5})}{8\sigma_\omega^3}k^2 &&\\
&= \sqrt{\frac{\pi}{2}}\frac{1}{\sigma_\omega}\left(1+\frac{3-\sqrt{5}}{4}\left(\frac{k}{\sigma_\omega}\right)^2\right).
\end{flalign}
For \(\sigma_\omega=1\) and small $k$, the correlation time to the second order in $k$ is given by
\begin{equation}
\tau_{\zeta}(k)\approx1.25+0.24k^2+O(k^4).
\end{equation}
Fig.~\ref{fig:smallk} shows how this quadratic scaling law closely matches the correlation times for $k \lesssim 0.8$; beyond this range, the correlation time continues to grow at a rate substantially slower than parabolic until it reaches its maximum. Adding the next non-trivial (fourth) order in $k$ as for the correlation function sketched in \cite{Prüser_Engel_2024} and kindly provided to us by these authors, leads to a lengthy expression, including several integrals that have to be numerically evaluated. In particular, the fourth order does not capture the maximum of the correlation time; we therefore abstain from including this next contribution.

\section{Rescaling arguments and strong coupling disorder limit}
\begin{figure}[h]
\includegraphics[width=\columnwidth]{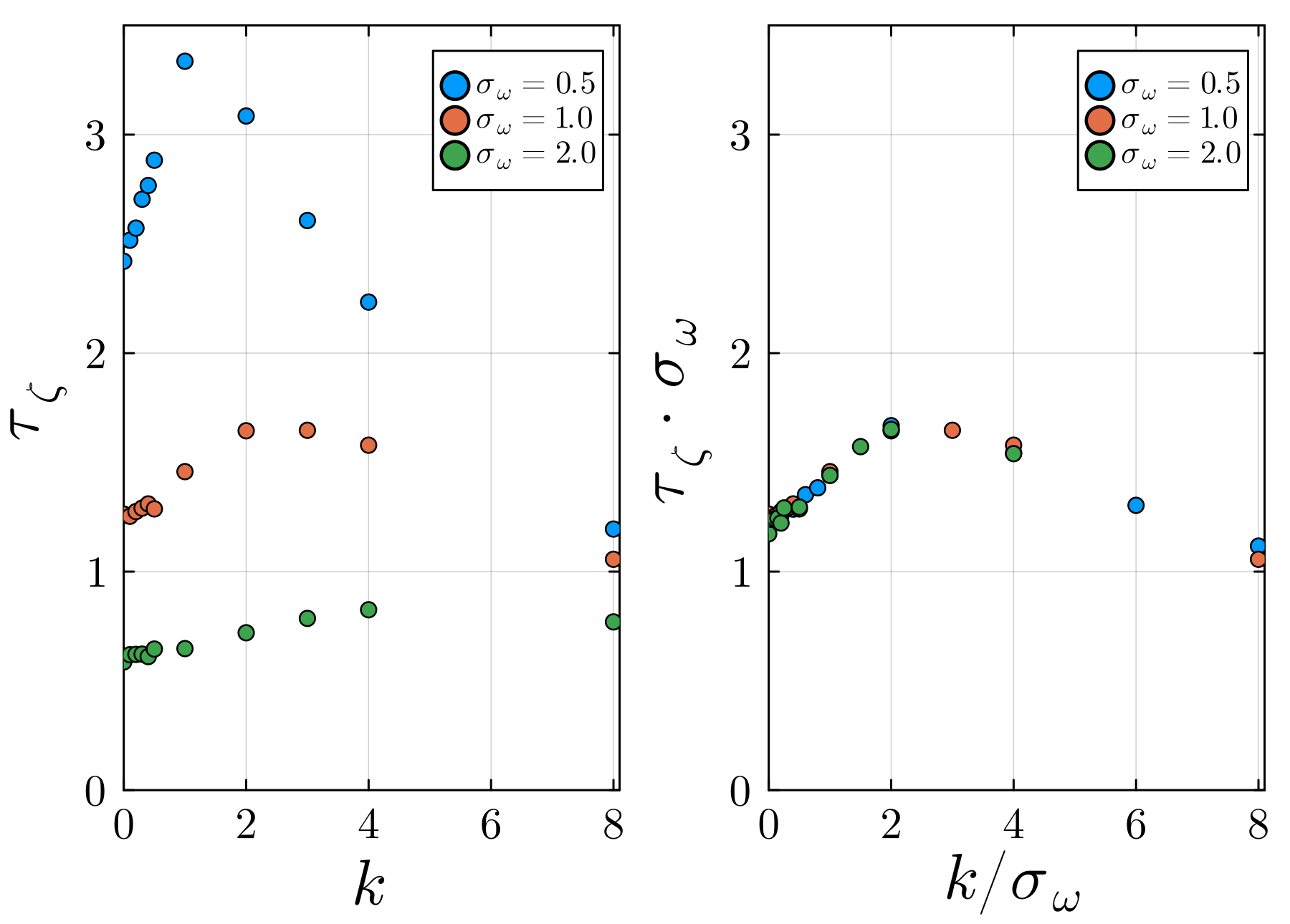}
\caption{\label{fig:rescaling} Correlation time \(\tau_\zeta\) obtained by simulating the system for different values of \(k\) and \(\sigma_\omega\) (left). The same correlation times collapse onto a single curve, the one corresponding to $\sigma_\omega= 1$, after rescaling the system (right). }
\end{figure}

To study the behavior of \(\tau_\zeta(k)\) for large values \(k \gg \sigma_\omega\) we exploit the scaling properties of Eq. \eqref{kur2}, that we state here again in a slightly modified form
\begin{equation}
    \dot\theta_\ell(t) = \sigma_\omega G_\ell + k\cdot\mathfrak{Im} \left[e^{-i\theta_\ell(t)}\sum_m{\frac{G_{\ell m}}{\sqrt{N}}e^{i\theta_m(t)}}\right].
\end{equation}
We can now rescale time, either in units of \(\sigma_\omega^{-1}\) or of \(k^{-1}\) (see e.g. \cite{LeoPaz25}). In the first case, dimensionless variables  \(\hat{t}=t\cdot \sigma_\omega\) and  \(\hat{k}=k/\sigma_\omega\) are introduced resulting in
\begin{equation}
    \dot\theta_l(\hat{t})=G_l+\hat{k} \cdot\mathfrak{Im} \left[e^{-i\theta_l(\hat{t})}\sum_m{\frac{G_{lm}}{\sqrt{N}}e^{i\theta_m(\hat{t})}}\right].
\label{rescaledk}
\end{equation}
This formulation is equivalent to the original one with rescaled time \(\hat{t}\) and  \(\sigma_\omega=1\). By tuning only \(\hat{k}\) and appropriately rescaling time, the original system can be reproduced for any combination of \(\sigma_\omega, k\), as shown in Fig.~\ref{fig:rescaling}.

Analogously, in the second case we define rescaled variables \(\hat{t}=t\cdot k\) and  \(\hat{\sigma}=\sigma_\omega/k\) and obtain
\begin{equation}
\dot\theta_\ell(\hat{t})=\hat{\sigma}G_\ell+\mathfrak{Im} \left[e^{-i\theta_\ell(\hat{t})}\sum_m{\frac{G_{\ell m}}{\sqrt{N}}e^{i\theta_m(\hat{t})}}\right],
\end{equation}

parametrized by \(\hat{\sigma}\) alone. Conveniently, this reformulation allows to neglect the term containing the \(\hat{\sigma}\) dependence in the regime where \(k\gg\sigma_\omega\), giving
\begin{equation}
\dot\theta_\ell(\hat{t})\approx\mathfrak{Im} \left[e^{-i\theta_\ell(\hat{t})}\sum_m{\frac{G_{\ell m}}{\sqrt{N}}e^{i\theta_m(\hat{t})}}\right], \quad k\gg\sigma_\omega. \label{rescaledeq}
\end{equation}
This system effectively behaves as the one governed by \eqref{Kur2} for very large values of \(k\). From its correlation time \(\hat{\tau}_\zeta\) one can infer \(\tau_\zeta(k)\) in this limit as:
\[\tau_\zeta(k) \underset{k\gg \sigma_\omega}{\longrightarrow}\frac{\hat{\tau}_\zeta}{k}.\]
Numerically integrating Eq. \eqref{rescaledeq} over a time window \(T = 2000\) we computed one hundred measurements of \(\hat{\tau}_\zeta\) each given by the corresponding power spectrum \(S_\zeta\) at zero frequency. The mean over the hundred estimates, with its standard error, is
\begin{equation}
    \hat{\tau}_\zeta = 10.39 \pm 0.02.
\end{equation}

\begin{figure}[h]
\includegraphics[width=\columnwidth]{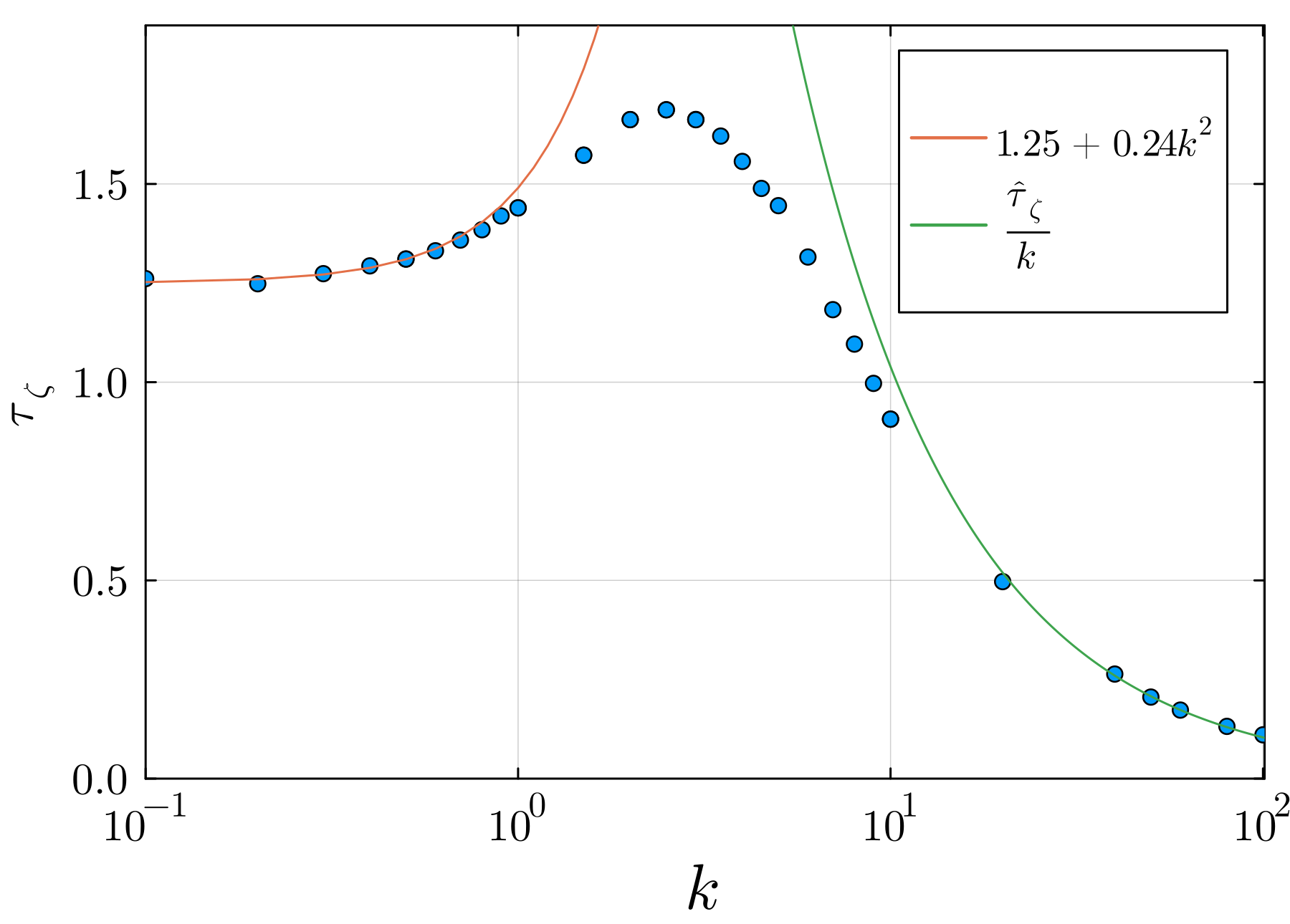}
\caption{\label{fig:bothregimes} Comparison of correlation times of the network noise obtained by numerical simulations with the estimates computed for the two regimes.}
\end{figure}

In Fig.\ref{fig:bothregimes} we show how the network noise correlation time interpolates between the asymptotic regimes of weak and strong network disorder and how it necessarily crosses over through a maximum in between.

\section{Summary and discussion}

In this work, we considered the statistical properties of the disordered Kuramoto model in the asynchronous regime, specifically the effect of the coupling disorder strength on the spectra and correlations of the system's observables.
We focused our attention on the multiplicative network noise that the system exerts on each oscillator’s dynamics, which is proportional to the sum of the contributions of all oscillators. By examining the correlation times of the network noise for different disorder strengths, we found a non-monotonic dependence, with a maximum at intermediate coupling disorder. This unexpected feature motivated the analysis presented in this paper.

To obtain an analytical description of this relation we implemented two different approaches. In the weak-disorder regime, Prüser and Engel’s perturbative expansion in coupling disorder strength \(k\) led to an approximate expression to second order in \(k\); for the case of strong coupling disorder, we exploited the scaling properties of the model to derive the dependence of the correlation time for large \(k\).

The non-monotonic behavior of $\tau_\zeta(k)$ can be interpreted as an instance of coherence resonance \cite{GanDit93,PikKur97,LinGar04,pisarchik-2022} in the broader sense: there exists an optimal coupling disorder intensity $k^*$ at which the network noise exhibits maximum temporal coherence. Unlike the classical coherence resonance observed in excitable systems with a dynamical external noise instead of a frozen coupling disorder, here a different mechanism is involved.

\begin{figure}[h]
\includegraphics[width=\columnwidth]{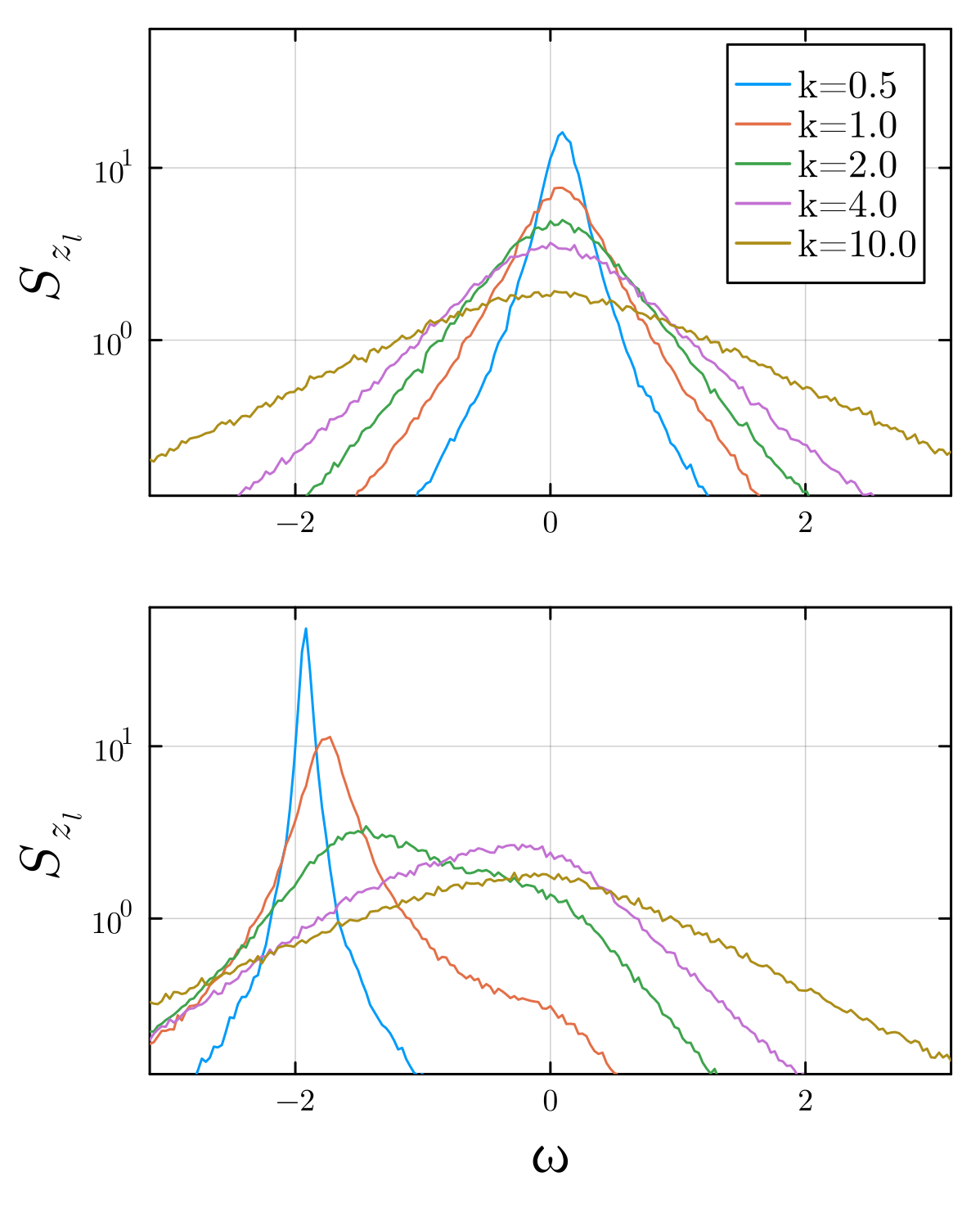}
\caption{\label{fig:single2} Power spectra \(S_{z_l} \) of a single oscillator with natural frequency $\omega_l = 0.1$ (top) and $\omega_l = -2.0$ (bottom), shown for different values of coupling disorder strength \(k\).}
\end{figure}

The maximum in the correlation time can be attributed to the asymmetric broadening of the power spectrum of the single oscillators when the coupling disorder is increased. For the $\ell$-th oscillator with $\omega_\ell$ in the tail of the frequency distribution (\(|\omega_\ell| > \sigma_\omega\)), the spectral density is asymmetrically distributed around $\omega_\ell$, cf. the characteristic ``shoulders" towards zero frequency apparent in Figs. \ref{fig:single oscillator} and \ref{fig:single2}. 
This asymmetry is due to the natural frequencies being normally distributed around zero: the driving pool of each oscillator \(\ell\) contains more oscillators with frequencies closer to zero than to \(2\omega_l\), resulting in a stronger drive towards lower frequencies. 
When the power spectrum \(S_\zeta(\omega)\) is computed superimposing and averaging the single-oscillator spectra according to Eq. \eqref{nndef}, these excess spectral contributions accumulate constructively at \(\omega=0\), enhancing  \(S_\zeta(0)\) and thus, according to Eq. \eqref{eq:tau_S_0}, the correlation time.
This phenomenon competes with peak lowering and broadening of oscillators with natural frequencies close to zero. The interplay between these two mechanisms is responsible for the non-monotonicity of \(\tau_\zeta(k)\).
Unfortunately, this cannot be described analytically yet.

The findings discussed so far suggest that, counterintuitively, the regime in which the network noise carries the longest temporal trace of the system’s past dynamics is that of intermediate connectivity disorder.
In addition, oscillators in a network that receive such long-correlated noisy fluctuations as an effective drive,  may also respond to time-varying external stimuli (not included in our model) more slowly and with greater temporal integration.

Additional investigations could explore whether and how the observed maximum could be enhanced, for example, by considering other frequency distributions than Gaussian or by introducing partial symmetry in the couplings. The latter has been found to cause a volcano transition in the distribution of the local order parameter \cite{Daido_1992}, even at relatively low degree of symmetry \cite{Prüser_Engel_2024}. Our preliminary simulations indicate that the maximum in the correlation time as a function of $k$ becomes larger when coupling coefficients between oscillators are positively correlated, i.e., $\langle \mathrm{K}_{\ell m}\mathrm{K}_{m \ell}\rangle / \langle \mathrm{K}_{\ell m}^2\rangle >0$. A slight increase in the maximum is also observed in the case of uniformly distributed natural frequencies. Furthermore, finding the value $\hat{\tau}_\zeta$ of the autocorrelation time in the limit $\sigma_\omega\to 0$ of identical oscillators is an open problem which may be related to persistent phase turbulence in random networks of identical Kuramoto-Sakaguchi phase oscillators \cite{ToeMas10,SebToe16} where asymmetry in the coupling function rather than heterogeneity in the coupling constants leads to an effective coupling disorder.

Another natural direction would be to study the effect of inertia on the correlation time of this model. In particular, it would be interesting to investigate how the minimum in the correlation time of the network noise at intermediate values of the mass, observed by Kati et al. \cite{Kati_Toenjes_Lindner_2025}, interacts with the maximum discussed in this paper, and which of the two effects dominates in different parameter regimes. These are exciting challenges for future studies.
\section*{Statements and Declarations}
\subsection*{Acknowledgments}
We would like to thank Axel Pr\"user and Andreas Engel for sharing their fourth-order results for the self-consistent correlation function with us.
\subsection*{Fundings}
BL acknowledges funding by grant LI 1046/10-1 from the Deutsche Forschungsgemeinschaft. 
\subsection*{Author contributions}
All authors contributed to the study conception, methodology and formal analysis. Investigation, software, visualization and the first draft were performed by Demetrio Di Donfrancesco. Supervision and validation were performed by Ralf Toenjes and Benjamin Lindner. Project administration and funding acquisition were performed by Benjamin Lindner. All authors commented on previous versions of the manuscript and approved the final version.
\subsection*{Data Availability Statement}
Data will be made available on request by the corresponding author.
\subsection*{Code Availability Statement}
Code will be made available on request by the corresponding author.
\subsection*{Conflict of interest} 
The authors declare that they have no conflict of interest.

%

\end{document}